\documentclass[conference]{IEEEtran}
\IEEEoverridecommandlockouts

\usepackage{cite}
\usepackage{amsmath,amssymb,amsfonts}
\usepackage{graphicx}
\usepackage{textcomp}

\usepackage{amsthm}
\usepackage{hyperref}

\usepackage{algorithmic,algorithm}
\usepackage[inline]{enumitem}

\usepackage{makecell}
\usepackage{booktabs}
\usepackage{multirow}
\usepackage{url}
\usepackage{xcolor} 
\usepackage{pifont}
\def\BibTeX{{\rm B\kern-.05em{\sc i\kern-.025em b}\kern-.08em
		T\kern-.1667em\lower.7ex\hbox{E}\kern-.125emX}}

\newtheorem{definition}{Definition}

\newcommand{\cmark}{\textcolor{green}{\ding{51}}} 
\newcommand{\xmark}{\textcolor{red}{\ding{55}}} 

\begin{document}
	
	\title{Automatic Rule Generation for Network Intent Assurance Using Decision Trees
	}
	
	\author{\IEEEauthorblockN{1\textsuperscript{st} Michael Franklin Mbouopda}
		\IEEEauthorblockA{\textit{Intelligent Operation and Management} \\
			\textit{Boyle Research Centre -- Huawei Technologies}\\
			michael.mbouopda@h-partners.com}
		\and
		\IEEEauthorblockN{2\textsuperscript{nd} Vincenzo Riccobene}
		\IEEEauthorblockA{\textit{Intelligent Operation and Management} \\
			\textit{Boyle Research Centre -- Huawei Technologies}\\
			vincenzo.riccobene@huawei-partners.com}
	}
	
	\maketitle
	
	\begin{abstract}
		Explainable Artificial Intelligence (XAI) aims to make AI models more transparent to humans and has become essential in multiple industries. Specifically, in the context of network service assurance, XAI can assist domain experts in understanding what characterizes network incidents, making it easier and faster to fix issues, thereby significantly reducing the mean time to repair (MTTR). However, current XAI models always provide only partial explanations, as they are constructed using prediction objective functions. In this work, we propose the Beam Decision Tree (BDT), an XAI model that generalizes decision tree induction by retaining the top-k splits at each level, producing multiple alternative and complementary explanations of AI predictions. Our method produces human-readable explanation rules from raw data within seconds on state-of-the-art datasets. Our experiments demonstrate that BDT not only outperforms existing XAI models in terms of rule generation speed and rule quality but also uniquely offers alternative and complementary explanations. Notably, BDT can generate 77 rules for explaining service-level agreement violations in telecommunication networks under 1 minute, whereas the best exiting model takes 5 hours to generate only 2 rules.
	\end{abstract}
	

	\section{Introduction}
	As AI models grow more complex, understanding how they make decisions remains a central challenge in data analysis. Explainable AI (XAI) methods address this need by making the behavior of models transparent, especially in domains where decisions must be auditable or aligned with domain expertise. For instance, in medicine \cite{ali2023explainable}, law \cite{mccarty2013reflections}, and networking \cite{zilli2024inferring}, interpretable models help practitioners validate predictions and relate them to meaningful patterns in the data. Across these settings, rule-based explanations remain valuable because they expose decision logic in a concise and human-readable form.
	
	XAI methods are often grouped into two broad families. Glass-box models—such as linear models, rule-based systems \cite{yang2017scalable}, and decision trees \cite{quinlan1986induction,lin2020generalized}—are inherently interpretable. Black-box models, by contrast, require post-hoc explainers, either model-agnostic (e.g., LIME \cite{ribeiro2016should}) or model-specific (e.g., class activation maps \cite{zhou2016learning}).
	
	Beyond this distinction, XAI can also be categorized by the form of explanation. Feature-attribution methods (e.g., linear models, LIME) quantify how individual features contribute to a prediction, whereas rule-based and tree-based approaches communicate logic in the form of IF–THEN rules, offering discrete, human-readable decision pathways.
	
	Most XAI methods focus on producing a single, compact explanation optimized for predictive fidelity. While effective for summarization, this single-path view often fails to surface the multiple valid decision rationales present in real data. This limits a user’s ability to understand edge cases, assess alternative justifications, or contest a model’s reasoning—capabilities that are essential in high-stakes or ambiguous settings. To address this gap, we introduce eXhaustive Decision Trees (BDT), a tree-based model designed to expose diverse and complementary rules within a controlled search space, offering a complete basis for human-centered oversight. 
	
	A simple comparison with Scalable Bayesian Rule Lists (SBRL) \cite{yang2017scalable} and standard Decision Trees (DT) \cite{quinlan1986induction} on the Iris dataset \cite{misc_iris_53} illustrates the difference. As shown in Table~\ref{tab:exhaustiveness-illustration-iris}, SBRL returns a single (often lengthy) rule, while DTs produce only a narrow subset of explanations due to greedy splits. BDT, in contrast, yields a broader and more varied rule set, including multiple single-condition rules with perfect precision for the classes setosa and virginica, whereas DTs produce few or none. This diversity is not merely quantitative: it provides redundant, semantically distinct explanations --- e.g., setosa can be predicted independently from petal length or petal width --- improving interpretability and robustness when features are missing or noisy. These results show how moving toward explanation completeness can strengthen human oversight and better align model behavior with user needs.
	
	\begin{table}
		\centering
		\caption{Single-condition rules on the Iris dataset. Features: sw = sepal width, sl = sepal length, pl = petal length, pw = petal width. P = Precision and R = Recall.}
		\begin{tabular}{llrr}
			\toprule
			\textbf{Model} & \textbf{Rule} & \textbf{P} & \textbf{R} \\
			\midrule
			SBRL & IF sw in [3.4,4.4) THEN setosa & 0.83 & 0.60\\
			& ELIF sl $\ge$ 7.9 THEN not setosa & - & 0.00\\
			& ELIF sw $\ge$ 4.4 THEN setosa & 1.00 & 0.02 \\
			& ELSE setosa. & 0.16 & 0.38\\
			\midrule
			DT & IF pl  $\le$ 2.45 THEN setosa. & 1.00 & 1.00\\
			\midrule
			BDT & IF sl  $\le$ 4.85 THEN setosa. & 1.00 & 0.32\\
			& IF pl  $\le$ 2.45 THEN setosa. & 1.00 & 1.00\\
			& IF pw  $\le$ 0.8 THEN setosa. & 1.00 & 1.00\\
			& IF sl  $>$ 7.05 THEN viginica. & 1.00 & 0.24\\
			& IF pl  $>$ 5.05 THEN viginica. & $0.97$ & 0.82\\
			& IF pw  $>$ 1.85 THEN viginica. & 1.00 & 0.68\\
			\bottomrule
		\end{tabular}
		\label{tab:exhaustiveness-illustration-iris}
	\end{table}

	A major reason current XAI methods lack exhaustiveness is that they are optimized for predictive accuracy rather than for revealing the full set of valid relationships in the data. This pushes models toward minimal, high-performing explanations that overlook important alternatives. As Quinlan noted: “There are usually multiple correct decision trees for a given dataset” \cite{quinlan1986induction}. These alternatives often capture complementary insights. In prediction, choosing a single model may be adequate, but in explanation---especially when human oversight is required---this reductionism can hide important patterns. Less frequent but accurate explanations can be just as critical as dominant ones. For instance, in healthcare, common COVID-19 symptoms such as fever or headache are easy to identify, but less frequent symptoms such as dizziness, loss of taste, and red eye are also essential for diagnosis \cite{tavakolifard2022clinical}. In networking, service degradation can arise from independent symptoms such as packet drops, interface failures, or BGP withdrawal spikes \cite{feng2023daisy}. Capturing all such signals supports both understanding and effective mitigation. Thus, while a good explainer must be a good predictor, a good predictor is not necessarily a good explainer. Finally, insights from social psychology emphasize that phenomena often admit multiple valid explanations, each comprising clauses that are individually necessary and collectively sufficient \cite{miller_explanation_2019}. To our knowledge, BDT is the first XAI method that explicitly targets exhaustiveness by surfacing a broad set of diverse and complementary explanations. Table \ref{tab:xdt-vs-sota-features} compares BDT with leading rule-based methods—SBRL \cite{yang2017scalable}, CORELS \cite{angelino2018corels}, traditional Decision Trees \cite{quinlan1986induction}, and RRL \cite{wang2021scalable} across five practical criteria: support for multiclass tasks, numerical features, categorical features, non-binary categories, and the ability to surface a broad set of valid rules. BDT is the only method that satisfies all criteria simultaneously. Importantly, it operates directly on raw tabular data, without discretization or binarization, while still producing a comprehensive set of candidate explanations. We omit ensemble methods such as Random Forests, whose stochastic construction makes exhaustive and consistent rule extraction infeasible.
	
	\begin{table}
		\centering
		\caption{Comparison of BDT's features vs SOTA's}
		\begin{tabular}{lccccc}
			\toprule
			& \makecell{multi-\\class} & \makecell{num.\\feat.} & \makecell{cat.\\feat.} & \makecell{non-binary\\cat.} & \makecell{Exhau-\\stive} \\
			\midrule
			SBRL & \xmark & \xmark & \cmark & \xmark & \xmark \\
			CORELS & \xmark & \xmark & \cmark & \xmark & \xmark \\
			DT & \cmark & \cmark & \cmark & \cmark & \xmark \\
			RRL & \cmark & \cmark & \xmark & \xmark & \xmark \\
			BDT (ours) & \cmark & \cmark & \cmark & \cmark & \cmark \\
			\bottomrule
		\end{tabular}
		\label{tab:xdt-vs-sota-features}
	\end{table}
	
	The remainder of this paper is structured as follows: Section~\ref{sec:problem-formalization} formalizes the exhaustive XAI problem. Section~\ref{sec:xdt} presents BDT, our proposed solution. Experiments and results are discussed in Section~\ref{sec:experiment}, with a networking case study in Section~\ref{sec:case-study}. Finally, Section~\ref{sec:conlusion} concludes and outlines future directions.
	
	
	\section{Problem formalization}\label{sec:problem-formalization}
	In this section, we give a formal definition of the Exhaustive eXplainable Artificial Intelligence (eXAI) problem. Let $\mathcal{D} = \left(\mathcal{X}, \mathcal{Y}\right)$ be a dataset of size $N$ and $(x, y) \in \mathcal{D}$ a sample from that dataset. $x = [x_i]_{i=1}^{f}$ is a vector such that each $x_i$ is either a continuous (e.g., the car's size) or a discrete value (e.g., the car's color). For regression problems, $y$ is a continuous value (e.g., the car's price) and for classification problems $y$ is a discrete value (e.g., the car's type). The objective of eXAI is to find $\mathcal{M} = \left\{m_j:\mathcal{X} \rightarrow \mathcal{Y}\right\}_{j=1}^b$, a set of explainable mappings modeling the relationship between $\mathcal{X}$ and $\mathcal{Y}$ such that $m_j = \arg\!\min_m \left\{\frac{1}{N}\sum_{i=1}^{N}l(m(x_i), y_i)\right\}$. The solution set $\mathcal{M}$ must fulfill the following properties:
	\begin{enumerate}
		\item explainability: each $m_j$ must be a white-box model (e.g., decision tree, linear model, rule-based model), or the combination of a black-box model and a post-hoc explanation method (e.g. deep neural network + LIME),
		\item complementarity: $\forall i, j, i \ne j, m_i \ne m_j$. Each $m_j$ brings an additional explanation for a subset of the dataset,
		\item exhaustiveness: $b$ is an upper bound for the maximum number of explanations that can be generated per sample. 
	\end{enumerate} 
	The function $l(\cdot, \cdot)$ measures the quality of each explanation model in the solution set---it could be fo instance the squared error for a regression problem or the cross-entropy loss for a classification scenario. It can be observed that current XAI models are solutions to a the specific case of the eXAI problem where $b=1$. In the next section we describe our solution to the eXAI problem.
	
	\section{Beam Decision Tree}\label{sec:xdt}
	
	\begin{figure*}[ht]
		\centering
		\includegraphics[width=\textwidth]{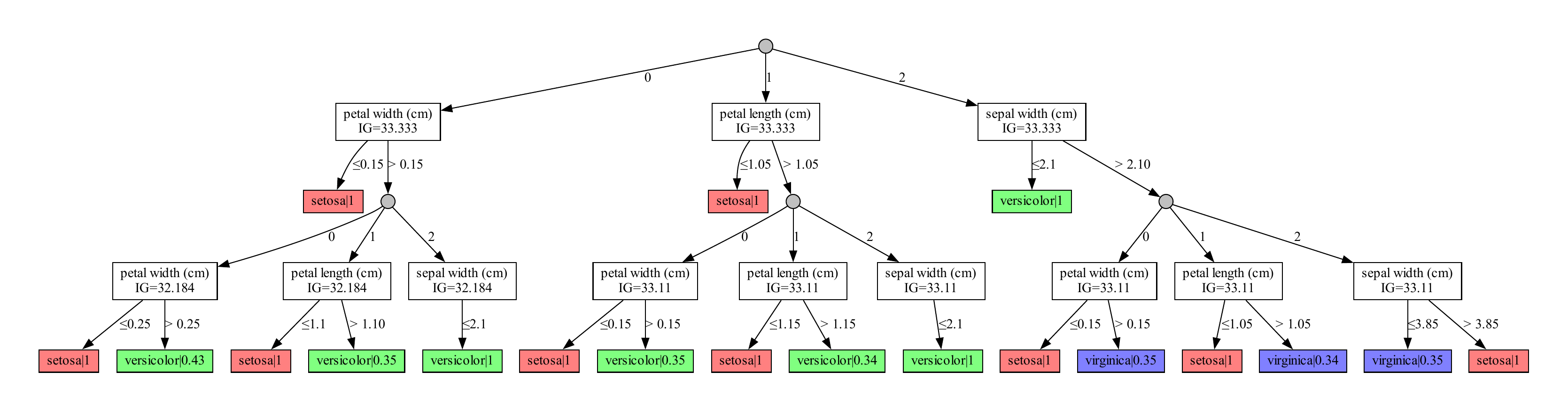}
		\caption{An BDT trained on the iris dataset. Gray circles represent beam nodes. Each leaf node shows the most likely class and its probability.}
		\label{fig:xdt-iris-d2-b3}
	\end{figure*}
	
	The eXAI problem defined above is challenging, particularly because of the large solution space. In this section, we solve a relaxed version of the problem. Specifically, we suppose that each $m_j$ in the solution set is a decision tree, thus the provided explanations are in the form \textit{IF conditions THEN outcome}. For a given dataset, there are typically multiple correct decision trees \cite{quinlan1986induction}. Therefore, a solution set to our eXAI problem can be obtained by generating all possible decision trees for the input dataset. 
	
	\subsection{Exhaustive search solution}
	A naive algorithm to build our solution would be a modified version of the greedy tree induction algorithm that explores the whole solution space, building all the trees, extracting rules from the tree, discarding the duplicates and the inaccurate ones. This brute force approach would be difficult to applied even on tiny datasets as the overall time complexity of this algorithm is exponential. More specifically, the time and space complexity of this exhaustive search approach would be $O(f\times N \log N + N^2 f^{maxDepth})$ and $O(Nf + f^{maxDepth})$ respectively, where $f$ is the number of features and $N$ is the number of samples in the dataset.

	\subsection{Beam search solution}
	
	In this section, we propose an efficient and practical solution to the eXAI problem by hypothesizing that most of the rules generated by the exhaustive search approach are not part of the solution. Therefore, avoiding building these irrelevant rules will speed up the algorithm drastically while reducing the memory consumption. Instead of searching the full solution space greedily, we use beam search to guide the tree induction process, retaining the top-b splits at each level. The resulting model is called a Beam Decision Tree (BDT), where each internal node is replaced by a beam node -- a set of b alternative splits.
	
	\begin{definition}[Beam node]
		A logical entity that groups a list of nodes (i.e., splits), making them alternatives to each other.
	\end{definition}
	
	Figure \ref{fig:xdt-iris-d2-b3} is an illustration of a BDT trained on the Iris dataset. Alternative splits are arranged left to right from higher information gain to lower. Gray circles represent beam nodes. 
	
	A decision tree can be obtained from a BDT model by sampling a node from each beam node. For instance, choosing the node with the highest information gain all the time will produced the classical decision tree used for prediction (classification and regression). In the next section, we describe the BDT induction algorithm.
	
	\begin{definition}[Capacity of a BDT or beam width (b)]\label{def:capacity}
		The maximum number of alternative splits in each beam node. 
	\end{definition}
	
	\begin{definition}[Valid alternative splits (VAS)]\label{def:vas}
		A split whose information gain (ig) is at least k percent the one of the best alternative split in the beam node. Let $s_1, s_2,...,s_b$ be the alternative splits in an beam node, $\hat{ig} = \max_{1 \le j \le b} \{ig(s_j)\}$, then:
		\begin{equation}
			VAS = \left\{s_j: |\hat{ig} - ig(s_j)| \le k \times \hat{ig} \right\}, 0 < k \le 1.
		\end{equation}
	\end{definition}
	
	The valid alternative split coefficient $k$ in Definition \ref{def:vas} can be set appropriately to control the extent to which the solution space is explored beyond the local optimal split, thereby facilitating the discovery of additional explanations. 
	
	While BDT supports standard impurity criteria such as entropy and Gini for discovering rules across all classes, certain applications require explanations tailored to a single positive class. FOIL \cite{quinlan1990foil} provides a class-specific alternative. We adapt FOIL for decision-tree induction so that BDT can emphasize high-accuracy rules for a designated class while retaining the ability to use entropy or Gini when multi-class explanations are preferred.
	\begin{definition}[FOIL criterion]
		Given a dataset with $p$ positive and $n$ non-positive classes, the FOIL criterion is defined as follows:
		\begin{equation}
			FOIL(p, n) = -\log\frac{p}{p + n}
		\end{equation}
	\end{definition}

	\begin{definition}[FOIL information gain for rule induction]\label{def:foil-ig-rule}
		A rule covering $p$ positives and $n$ non-positives instances, when extended with a new literal, yields $p'$ and $n'$ instances with the following FOIL gain:
		\begin{equation}
			FOIL\_ig(p, n, p', n') = p' \times \left(FOIL(p, n) - FOIL(p', n')\right).
		\end{equation}
	\end{definition}
	
	Growing a rule in a rule-based classifier is analogous to performing a split in a decision tree. The key difference is that extending a rule produces a single new rule, whereas a tree split generates multiple branches. To account for this distinction, we adapt the FOIL information gain so that it aggregates the gain contributed by all child nodes. Using $p$, $n$, $p'$, and $n'$ as described in Def. \ref{def:foil-ig-rule}, we define the FOIL-based information gain that can be used for tree induction:
	\begin{equation}
		\left(FOIL(p, n)-\min_{\forall p_i', n_i'}FOIL(p_i', n_i')\right) \sum_{i=1}^{nChildren}\frac{p_i'}{nChildren}.
	\end{equation}
	This formulation prioritizes splits that concentrate many positive instances into a single child node, even if the remaining child nodes are left highly heterogeneous. The following properties of FOIL could cause practical issues: 
	\begin{enumerate*}[label*=\textit{\arabic*)}]
		\item there is no upper bound, making it difficult to have a natural sense of how homogeneous is the dataset given a value of the information criterion. 
		\item  it is undefined for $p=0$. This situation is very common in decision tree induction and is an indication of a good split.
		\item the associated gain could be negative and infinite.
	\end{enumerate*}. 
	To address these issues, we introduce the GFOIL information criterion, which preserves FOIL’s ability to favor highly accurate rules while avoiding these undesirable properties.
	
	\begin{definition}[GFOIL]
		For $p$ positive and $n$ non-positive instances, GFOIL is defined as:
		\begin{equation}
			GFOIL(p, n)=1-(\frac{p}{p+n})^2
		\end{equation}
	\end{definition}
	GFOIL is bounded in $[0, 1]$, is defined in $\mathcal{R}$, is faster to compute than FOIL. The associated gain is bounded in $[-p, p]$.
	
	
	\begin{algorithm}
		\caption{BDTBuilder}\label{alg:xdt-builder}
		\begin{algorithmic}[1]
			\REQUIRE $\mathcal{X}, \mathcal{Y}$, maxDepth, currDepth, k, b
			
			\IF{currDepth = maxDepth \OR $|$unique($\mathcal{Y})| < 2$}
			\RETURN createLeafNode($\mathcal{Y}$)
			\ENDIF
			
			\STATE $allSplit \leftarrow findSplits(\mathcal{X}, \mathcal{Y})$ \COMMENT{returns splits sorted w.r.t their information gain}
			\STATE $topBsplit \leftarrow selectTopBSplit(allSplit, b)$ \COMMENT{Def. \ref{def:capacity}}
			\STATE $VAS \leftarrow selectValidSplits(topBsplit, k)$ \COMMENT{Def. \ref{def:vas}}
			
			\IF{len(VAS) = 0}
			\RETURN createLeafNode($\mathcal{Y}$)
			\ENDIF
			
			\STATE eNode $\leftarrow$ createExhaustiveNode()
			\FORALL{(feat, v, ig, l, r) in VAS}
			\STATE node $\leftarrow$ createNode(feat, v, ig)
			
			\STATE node.left $\leftarrow$ BDTBuilder($\mathcal{X}[l], \mathcal{Y}[l]$, maxDepth, currDepth+1)
			\STATE node.right $\leftarrow$ BDTBuilder($\mathcal{X}[r], \mathcal{Y}[r]$, maxDepth, currDepth+1)
			
			\STATE eNode.add(node) \COMMENT{add the node as alternative}
			\ENDFOR
			
			\RETURN eNode
			
		\end{algorithmic}
	\end{algorithm}
	
	We propose Algorithm~\ref{alg:xdt-builder} as an efficient heuristic for building a BDT. The builder takes as inputs the dataset $\left(\mathcal{X}, \mathcal{Y}\right)$, the maximum depth of the tree $maxDepth$, the current depth of the model $currDepth$, the VAS coefficient $k$, and the capacity $b$. The algorithm starts by checking if the maximum depth has been reached or if there is only one class in $\mathcal{Y}$, in which case a leaf node is created and the algorithm ends (lines 1-3). Then the procedure $findSplit(\cdot, \cdot)$ is used to generate for each feature, the split that maximizes the information gain (line 4). Next comes the selection of the top-$b$ features with the highest information gain (line 5) followed by the removal of the non-valid alternative splits (line 6). If no VAS is found, a leaf node is created using $\mathcal{Y}$ and the algorithm ends (line 7-9). At this point of the algorithm, if no leaf node has been created so far, some VAS  have been found for the dataset. The next step is to create an beam node with these splits. This is done by first initializing the beam node (line 10), then for each VAS, a binary node is created with the corresponding feature $feat$, value $v$ and information gain $ig$ (line 12). Algorithm~\ref{alg:xdt-builder} is recursively called on instances that satisfy the condition $feat \leq v$ for numerical feature (respectively $feat = v$ for categorical ones) to build the left branch of the node (line 12). Similarly, the right branch is created using instances satisfying $feat > v$ for numerical features (respectively $feat \neq v$ for categorical feature) (line 14). Finally, the node just created is added in the beam node as the next alternative (line 15). After this loop, the created beam node is returned (line 17), ending the algorithm.
	
	\begin{algorithm}
		\caption{BeamDecisionTree}\label{alg:xdt}
		\begin{algorithmic}[1]
			\REQUIRE $\mathcal{X}, \mathcal{Y}$, maxDepth, k, b
			\STATE currDepth $\leftarrow$ 0
			\STATE tree $\leftarrow$ BDTBuilder($\mathcal{X}, \mathcal{Y}$, maxDepth, currDepth, k, b)
			\STATE rules $\leftarrow$ extractRules(tree)
			
			\RETURN rules
			
		\end{algorithmic}
	\end{algorithm}
	
	Algorithm~\ref{alg:xdt} builds BDT on the input dataset (line 1-2). Subsequently, the constructed model is traversed using either depth-first or breath-first search to generate the rules while ignoring duplicate ones (line 3).
	
	The time and memory complexity of this heuristic are $O(f\times N \log N + N^2b^{maxDepth})$ and $O(Nf + b^{maxDepth})$ respectively. The efficiency gain comes from the fact the capacity needed in practice for exhaustive explanation is significantly smaller than the number of features ($b \ll f$). Furthermore, $maxDepth$ should be kept relatively small to ensure the model's explainability by domain experts.
	
	We demonstrate in Section~\ref{sec:experiment} that BDT learns a more complete and diverse set of rules than any state-of-the art models even with b = 2. Furthermore, the brute force BDT can process datasets used to assess state-of-the-art rule-based models in just few seconds. Notably, BDT can process the Mushroom dataset \cite{mushroom_73} in 11 seconds, the ProBublica's COMPAS recidivism dataset \cite{larson2016compas} in 9 seconds, and the bank-marketing datasets \cite{bank_marketing_222} in 33 seconds while being fully exhaustive.
	
	\section{Experiment}\label{sec:experiment}
	This section presents the capabilities of BDT in delivering exhaustive explanations across state-of-the-art datasets commonly used in the evaluation of XAI methods. In addition, a real-world dataset from networking is also included. We implemented BDT in Python and conducted experiments on a standard desktop computer. We compare BDT to state-of-the-art models using clear, objective metrics: exhaustiveness (number of rules), precision, recall, F1, and rule length.
	
	\subsection{Comparison to the state-of-the-art methods}\label{sec:sota-cmp}
	
	In this section, we compare BDT to existing rule-generation models using standard metrics. BDT is designed for exhaustive rule discovery, producing a larger and more diverse set of high-quality rules than prior methods. To ensure interpretability, we limit the tree depth to 3 and use GFOIL by default. Detailed rules, datasets, and experimental settings are on the associated \footnote{Github repo: \url{https://github.com/frankl1/bdt}}, and a web application showing all the rules for each dataset in a friendly way has been developed and deployed online\footnote{Rule exploration app: \url{https://mxkpej5fusy2hgspwkg6vk.streamlit.app/}}. The datasets we are using in this section are the ones originally used to evaluate the existing methods.
	
	\subsubsection{BDT vs Scalable Bayesian Rule List (SBRL)} 
	In Table~\ref{tab:mushroom-rules-summary}, we compare SBRL \cite{yang2017scalable} to our propose method on the Mushroom dataset \cite{mushroom_73}.
	
	\begin{table}[htbp]
		\centering
		\caption{Results on the Mushroom dataset}
		\begin{tabular}{lrrrrr}
			\toprule
			\textbf{Model} & \textbf{Avg. Len} & \textbf{Avg. P} & \textbf{Avg. R} & \textbf{Avg. F1} & \textbf{\#rules} \\
			\midrule
			\multicolumn{6}{c}{Target class \textit{p}}\\
			\midrule
			SBRL & 7.00 & \textbf{1.00} & 0.25 & 0.35 & 4\\
			BDT & \textbf{2.93} & 0.98 & \textbf{0.31} & \textbf{0.46} & \textbf{663}\\
			\midrule
			\multicolumn{6}{c}{Target class \textit{e}}\\
			\hline
			SBRL & 10.00 & \textbf{1.00} & 0.20 & 0.25 & 5 \\
			BDT & 2.96 & 0.98 & \textbf{0.26} & \textbf{0.40} & \textbf{811} \\
			\bottomrule
		\end{tabular}
		\label{tab:mushroom-rules-summary}
	\end{table}  
	
	BDT generated rules for this dataset in 11 seconds. The rules generated by BDT are $2\%$ less precise than the ones produced by SBRL. However, BDT's rules satisfy $6\%$ more samples than SBRL rules in both classes. Overall, the rules produced by BDT have an F1 score $11\%$ and $15\%$ higher the F1 score of the rules produce by SBRL for both classes. Concerning the interpretability of the rules by humans, BDT generated rules that are at least $2.4$ times shorter than those produced by SBRL while achieving higher F1 score. Hence, BDT's rules lead to explanations that are in comparison easier for humans to understand. Finally, BDT generated about 163 times as many rules as SBRL for this dataset for both classes.  
	
	\begin{table}[htbp]
		\centering
		\caption{Results on the IBM Telco churn dataset}
		\begin{tabular}{lrrrrr}
			\toprule
			\textbf{Model} & \textbf{Avg. Len} & \textbf{Avg. P} & \textbf{Avg. R} & \textbf{Avg. F1} & \textbf{\#rules} \\
			\midrule
			\multicolumn{6}{c}{Target class \textit{Yes}}\\
			\midrule
			SBRL & \textbf{5.00} & \textbf{0.86} & \textbf{0.11} & \textbf{0.19} & \textbf{1}\\
			BDT & - & - & - & - & 0\\
			\midrule
			\multicolumn{6}{c}{Target class \textit{No}}\\
			\midrule
			SBRL & 6.67 & 0.76 & 0.17 & 0.27 & 6 \\
			BDT & \textbf{2.91} & \textbf{0.94} & \textbf{0.22} &\textbf{ 0.36} & \textbf{459} \\
			\bottomrule
		\end{tabular}
		\label{tab:telco-rules-summary}
	\end{table} 
	
	Table~\ref{tab:telco-rules-summary} summarizes the comparison between BDT and SBRL on the IBM Telco churn dataset \cite{IBM_telco_customer_churn}. On this dataset, BDT failed to generate rules with an F1 score at least equals to the one of the rules produced by SBRL for the class \textit{Yes}. However, the rules BDT generated for the other class outperform the ones generated by SBRL in all aspect. Notably, using BDT increases the precision by $18\%$, the recall by $5\%$, and the F1 score by $9\%$. On average, BDT's rules are 2.3 times shorter than SBRL's ones, making them more likely to be understood by humans. While SRBL generated 6 rules for non-churners, BDT produced 76 times as many rules while providing better quality and interpretability.  
	
	SBRL can only produce at most one explanation per sample, making it a non-exhaustive approach while BDT offers exhaustiveness by design. In particular, BDT provides on average up to $518\pm147$ explanations per sample.
	
	\subsubsection{BDT vs Certifiably Optimal RulE ListS (CORELS)}
	A comparison between CORELS \cite{angelino2018corels} and BDT on the ProPublica's dataset 
	is given in Table~\ref{tab:recidivism-rules-summary}.

	\begin{table}[htbp]
		\centering
		\caption{Results on the COMPAS recidivism dataset}
		\begin{tabular}{lrrrrr}
			\toprule
			\textbf{Model} & \textbf{Avg. Len} & \textbf{Avg. P} & \textbf{Avg. R} & \textbf{Avg. F1} & \textbf{\#rules} \\
			\midrule
			\multicolumn{6}{c}{Target class \textit{Yes}}\\
			\midrule
			CORELS & 4.00 & 0.69 & 0.13 & 0.23 & 4\\
			BDT & \textbf{2.97} & \textbf{0.94} & \textbf{0.57} & \textbf{0.66} & \textbf{742}\\
			\midrule
			\multicolumn{6}{c}{Target class \textit{No}}\\
			\midrule
			CORELS & 7.00 & 0.67 & 0.76 & 0.71 & 1 \\
			BDT & \textbf{2.92} & \textbf{0.94} & \textbf{0.77} & \textbf{0.85} & \textbf{748} \\
			\bottomrule
		\end{tabular}
		\label{tab:recidivism-rules-summary}
	\end{table} 
	
	CORELS generated 4 rules for the class \textit{Yes} with an average precision under $70\%$, a recall of $13\%$, and an F1 score of $23\%$. In contrast, BDT produced 185 time as many rules for the same class, achieving a precision of $94\%$, a recall of $57\%$, and an F1 score of $66\%$. Similar observations can realized for the class \textit{No} when using BDT. Notably, it generated 748 times as many rules compared to CORELS with a $14\%$ boost of the F1 score. BDT's rules are more likely to be understood by domain experts as they are $1.3$ to $2.3$ times shorter than those produced by CORELS. Due to its design, CORELS is unable to provide more than one explanation per sample on any dataset. In contrast, the number of explanations per sample given by BDT is limited by the capacity of the model (see Definition \ref{def:capacity}). 
	
	\subsubsection{BDT vs Rule-based Representation Learner (RRL)}
	The result of comparing RRL \cite{wang2021scalable} to BDT on the bank marketing dataset \cite{bank_marketing_222} is given in Table~\ref{tab:bank-marketing-rules-summary}. 
	
	\begin{table}[htbp]
		\centering
		\caption{Statistics of the rules for the bank-marketing dataset}
		\begin{tabular}{l|rrrrr}
			\toprule
			\textbf{Model} & \textbf{Avg. Len} & \textbf{Avg. P} & \textbf{Avg. R} & \textbf{Avg. F1} & \textbf{\#rules} \\
			\midrule
			\multicolumn{6}{c}{Target class \textit{Yes}}\\
			\midrule
			RRL & \textbf{6.33} & \textbf{0.65} & \textbf{0.03} & \textbf{0.05} & \textbf{3} \\
			BDT & - & - & - & - & 0 \\
			\midrule
			\multicolumn{6}{c}{Target class \textit{No}}\\
			\midrule
			RRL & 7.00 & 0.84 & 0.02 & 0.04 & 2 \\
			BDT & \textbf{2.96} & \textbf{0.92} & \textbf{0.14} & \textbf{0.21} & \textbf{1187} \\
			\bottomrule
		\end{tabular}
		\label{tab:bank-marketing-rules-summary}
	\end{table} 
	
	BDT was able to generate rules only the class \textit{No} on this dataset. It generated 593 times as many rules as RLL for that class with a precision of $92\%$, a recall of $15\%$, and an F1 score of $21\%$. In contract, RLL's rules achieve an average precision of $84\%$, a recall of $2\%$, for an F1 score of $4\%$. In addition, the rules produce by BDT are 2.36 time shorter than those produced by RRL. 
	
	\subsection{Case study: Rule generation for Network service assurance}\label{sec:case-study}
	
	\begin{table*}[htbp]
		\centering
		\caption{Statistics of the SLA violation rules. Duration is in minutes}
		\begin{tabular}{lccccccc}
			\toprule
			\textbf{Model} & \textbf{Avg. Len} & \textbf{Avg. P} & \textbf{Avg. R} & \textbf{Avg. F1} & \textbf{\#rules} & \textbf{Duration} & \textbf{Speedup} \\
			\midrule
			\midrule
			BDT\_gfoil &\textbf{ 1.00} & \textbf{1.00} & 0.84 & 0.91 & 1 & 0.93 & 1x \\
			BDT\_gini & 1.58 & 0.97 & \textbf{0.88} &\textbf{ 0.92} & \textbf{77} & 1.83 & 1.97x \\
			RRL & 1.50 & 0.99 & 0.77 & 0.87 & 2 & 325 & 349x\\
			CORELS & - & - & 0 & - & 0 & 0.5 & 0.54x\\
			SBRL & \multicolumn{7}{c}{Execution not finished after 5 hours} \\
			\bottomrule
		\end{tabular}
		\label{tab:sain-rules-summary}
	\end{table*} 
	
\begin{figure}[htbp]
		\centering
		\includegraphics[width=\linewidth]{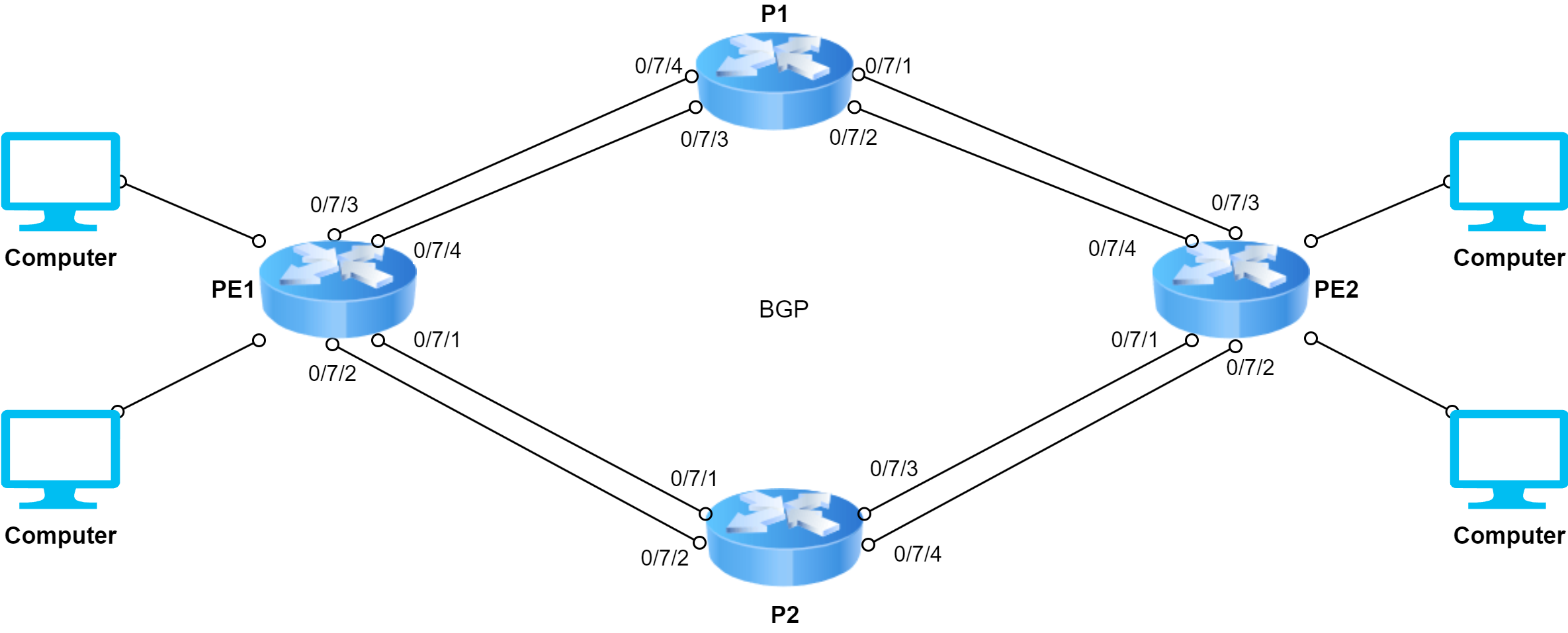}
		\caption{Topology of the case study}
		\label{fig:lab-topology}
	\end{figure}

	Network service assurance is one of the most important aspects of autonomous driving networks. Its goal is to guarantee that the network's behavior is always aligned with the intents expressed by users. For this end, real-time monitoring of the network is performed to detect any deviation from the expected behavior that would cause a service level agreement (SLA) violation. It is important not only to detect the deviation, but also to achieve that in an explainable way so that the resolution can be done as fast as possible. In this case study, our goal is to generate SLA violation rules for a network composed of physical devices (e.g., routers) and protocols (e.g., OSPF and BGP) to provide VPN services. Figure \ref{fig:lab-topology} shows the topology of the network. 262 metrics, including categorical (e.g., link-status and effective-router-id) and continuous ones (e.g., send-packets, car-drop-bytes) have been monitored on this network for 4 weeks, producing a dataset of 262 features and 79876 samples among which $14\%$ correspond to SLA violations. The times when the SLA violations happened during the monitoring phase are known. 
	
	Table~\ref{tab:sain-rules-summary} compare RRL, CORELS, SBRL, and BDT capability to generate rules that can explain SLA violations. In addition to the systematic evaluation of the rules, a manual validation has been done by a network expert.
	
	CORELS generated no SLA violation rules. RRL took 5 hours 25 mins to produce two rules, while BDT produced 77 rules in under 2 minutes---manual derivation of 31 rules would take two days to a network expert. BDT achieves higher recall than RRL, identifying three additional impacted network interfaces--- providing a broader view of the service health.

	\subsection{Main limitations of this work}\label{sec:limitations}
	
	While BDT demonstrates significant improvements in explanation completeness and diversity, it also inherits known limitations of greedy rule induction methods. Greedy search strategies can quickly yield sub-optimal solutions, but without guarantees on proximity to the optimum — particularly in imbalanced contexts. This likely explains why BDT failed to produce rules for the \textit{Yes} class in two datasets, potentially limiting interpretability for rare or underrepresented outcomes.
	
	Another limitation lies in user-centered relevance. Although BDT exposes a wide range of valid rules, it lacks a mechanism for tailoring explanations to specific user goals or contextual needs. This can lead to cognitive overload---especially in high-stakes domains where users must make timely, informed decisions. As \cite{miller_explanation_2019} argues, none of the rules that explain a given sample is more true than any of the others, but under particular contexts, some might be more relevant than others.
	
	Therefore, future work should explore preference-aware rule selection, interactive filtering, or human-in-the-loop tuning to better align exhaustive explanations with the diverse informational needs of stakeholders. These enhancements would support more effective human oversight, contestability, and trust calibration, making BDT a stronger foundation for alignment-critical AI systems.
	
	\section{Conclusion}\label{sec:conlusion}
	In this work, we introduced the Beam Decision Tree (BDT), a white-box model designed to generate diverse, human-interpretable rules from tabular data. Unlike traditional XAI methods that provide minimal or selective explanations, BDT emphasizes explanation completeness, supporting deeper and more reliable human understanding—especially in high-stakes or contested settings. Our experiments show that BDT produces more rules per sample than existing approaches, scales effectively to continuous, categorical, and multiclass data, and balances rule quality and computational cost. However, BDT inherits the known constraints of greedy rule induction, which may yield sub-optimal rules and struggle with rare or underrepresented classes. Additionally, while BDT exposes a broad range of valid rules, it currently lacks mechanisms to tailor explanations to specific user needs, which can lead to cognitive overload in time-sensitive contexts. Future work includes preference-aware rule selection, interactive or user-guided filtering, and exploring non-greedy strategies to better navigate the explanation space. These directions aim to improve alignment with human reasoning and decision-making. Overall, BDT advances the goal of AI systems that are not only accurate but intelligible, and aligned with human oversight.

	\bibliographystyle{./IEEEtran}
	\bibliography{./IEEEabrv,./biblio}

@inproceedings{
	ali2023explainable,
	title={Explainable Alzheimer{\textquoteright}s Disease Progression Prediction using Reinforcement Learning},
	author={Raja Farrukh Ali and Ayesha Farooq and Emmanuel Adeniji and John Woods and Vinny Sun and William Hsu},
	booktitle={XAI in Action: Past, Present, and Future Applications},
	year={2023},
	url={https://openreview.net/forum?id=joaWGug1CU}
}

@incollection{mccarty2013reflections,
	title={Reflections on TAXMAN: An experiment in artificial intelligence and legal reasoning},
	author={McCarty, L Thome},
	booktitle={Scientific Models of Legal Reasoning},
	pages={145--202},
	year={2013},
	publisher={Routledge}
}

@INPROCEEDINGS{zilli2024inferring,
	author={Zilli, Cristian and Sacco, Alessio and Monaco, Doriana and Okafor, Okwudilichukwu and Esposito, Flavio and Marchetto, Guido},
	booktitle={NOMS 2024-2024 IEEE Network Operations and Management Symposium}, 
	title={Inferring Visibility of Internet Traffic Matrices Using eXplainable AI}, 
	year={2024},
	volume={},
	number={},
	pages={1-6}
}

@inproceedings{lin2020generalized,
	title={Generalized and scalable optimal sparse decision trees},
	author={Lin, Jimmy and Zhong, Chudi and Hu, Diane and Rudin, Cynthia and Seltzer, Margo},
	booktitle={International Conference on Machine Learning},
	pages={6150--6160},
	year={2020},
	organization={PMLR}
}

@article{quinlan1986induction,
	title={Induction of decision trees},
	author={Quinlan, J. Ross},
	journal={Machine learning},
	volume={1},
	pages={81--106},
	year={1986},
	publisher={Springer}
}

@inproceedings{yang2017scalable,
	title={Scalable Bayesian rule lists},
	author={Yang, Hongyu and Rudin, Cynthia and Seltzer, Margo},
	booktitle={International conference on machine learning},
	pages={3921--3930},
	year={2017},
	organization={PMLR}
}

@inproceedings{ribeiro2016should,
	title={" Why should i trust you?" Explaining the predictions of any classifier},
	author={Ribeiro, Marco Tulio and Singh, Sameer and Guestrin, Carlos},
	booktitle={Proceedings of the 22nd ACM SIGKDD international conference on knowledge discovery and data mining},
	pages={1135--1144},
	year={2016}
}

@inproceedings{zhou2016learning,
	title={Learning deep features for discriminative localization},
	author={Zhou, Bolei and Khosla, Aditya and Lapedriza, Agata and Oliva, Aude and Torralba, Antonio},
	booktitle={Proceedings of the IEEE conference on computer vision and pattern recognition},
	pages={2921--2929},
	year={2016}
}

@misc{misc_iris_53,
	author       = {Fisher,R. A.},
	title        = {{Iris}},
	year         = {1988},
	howpublished = {UCI Machine Learning Repository}
}

@article{angelino2018corels,
	title={Learning certifiably optimal rule lists for categorical data},
	author={Angelino, Elaine and Larus-Stone, Nicholas and Alabi, Daniel and Seltzer, Margo and Rudin, Cynthia},
	journal={Journal of Machine Learning Research},
	volume={18},
	number={234},
	pages={1--78},
	year={2018}
}

@article{quinlan1990foil,
	title={Learning logical definitions from relations},
	author={Quinlan, J. Ross},
	journal={Machine learning},
	volume={5},
	pages={239--266},
	year={1990},
	publisher={Springer}
}

@misc{mushroom_73,
	title        = {Mushroom},
	year         = {1981},
	howpublished = {UCI Machine Learning Repository}
}

@article{miller_explanation_2019,
	title = {Explanation in artificial intelligence: {Insights} from the social sciences},
	volume = {267},
	issn = {00043702},
	shorttitle = {Explanation in artificial intelligence},
	language = {en},
	urldate = {2025-06-27},
	journal = {Artificial Intelligence},
	author = {Miller, Tim},
	month = feb,
	year = {2019},
	pages = {1--38},
}

@misc{IBM_telco_customer_churn,
	author = {IBM},
	title = {Telco Customer Churn on ICP4D},
	year = {2024},
	howpublished = {\url{https://github.com/IBM/telco-customer-churn-on-icp4d/tree/master/data}},
	note = {Accessed: 2024-10-07}
}

@misc{bank_marketing_222,
	author       = {Moro, S. and Rita, P. and Cortez, P.},
	title        = {{Bank Marketing}},
	year         = {2014},
	howpublished = {UCI Machine Learning Repository}
}

@article{wang2021scalable,
	title={Scalable rule-based representation learning for interpretable classification},
	author={Wang, Zhuo and Zhang, Wei and Liu, Ning and Wang, Jianyong},
	journal={Advances in Neural Information Processing Systems},
	volume={34},
	pages={30479--30491},
	year={2021}
}

@article{larson2016compas,
	title={How we analyzed the COMPAS recidivism algorithm},
	author={Larson, Jeff and Mattu, Surya and Kirchner, Lauren and Angwin, Julia},
	journal={ProPublica},
	year={2016}
}

@article{tavakolifard2022clinical,
	title={Clinical symptoms of COVID-19 and their association with disease outcome},
	author={Tavakolifard, Negah and Moeini, Mina and Haddadpoor, Asefeh and Heidari, Kamal and Rezaee, Mostafa and Amini, Zahra},
	journal={Advanced Biomedical Research},
	volume={11},
	number={1},
	pages={2},
	year={2022},
	publisher={Medknow}
}

@inproceedings{feng2023daisy,
	title={Daisy: Practical Anomaly Detection in large BGP/MPLS and BGP/SRv6 VPN Networks},
	author={Feng, Alex Huang and Francois, Pierre and Frenot, St{\'e}phane and Graf, Thomas and Du, Wanting and Lucente, Paolo},
	booktitle={Proceedings of the Applied Networking Research Workshop},
	pages={8--14},
	year={2023}
}
	
\end{document}